\documentclass[
reprint,
superscriptaddress,
amsmath,amssymb,
aps,
prb,
]{revtex4-2}

\usepackage{graphicx}
\usepackage{dcolumn}
\usepackage{bm}
\usepackage{color}
\usepackage[normalem]{ulem}
\usepackage{hyperref}
\usepackage[version=4,arrows=pgf-filled,
mathfontname=mathsf]{mhchem}
\usepackage{gensymb}

\begin{document}

\preprint{APS/123-QED}

\title{Character of the metamagnetic phase transition of \ce{UTe2} near the critical pressure}
\author{Gicela Saucedo Salas}
\affiliation{Maryland Quantum Materials Center, Department of Physics, University of Maryland, College Park, Maryland 20742, USA}
\author{Corey E. Frank}
\affiliation{Maryland Quantum Materials Center, Department of Physics, University of Maryland, College Park, Maryland 20742, USA}
\affiliation{NIST Center for Neutron Research, National Institute of Standards and Technology, Gaithersburg, Maryland 20899, USA}
\author{Sylvia K. Lewin}
\affiliation{Maryland Quantum Materials Center, Department of Physics, University of Maryland, College Park, Maryland 20742, USA}
\affiliation{NIST Center for Neutron Research, National Institute of Standards and Technology, Gaithersburg, Maryland 20899, USA}
\author{David Graf}
\affiliation{National High Magnetic Field Laboratory, Florida State University, Tallahassee, Florida 32313, USA}
\author{Jared Z. Dans}
\affiliation{Maryland Quantum Materials Center, Department of Physics, University of Maryland, College Park, Maryland 20742, USA}
\author{Johnpierre Paglione}
\affiliation{Maryland Quantum Materials Center, Department of Physics, University of Maryland, College Park, Maryland 20742, USA}
\affiliation{Canadian Institute for Advanced Research, Toronto, Ontario, Canada M5G 1Z8}
\author{Nicholas P. Butch}
\affiliation{Maryland Quantum Materials Center, Department of Physics, University of Maryland, College Park, Maryland 20742, USA}
\affiliation{NIST Center for Neutron Research, National Institute of Standards and Technology, Gaithersburg, Maryland 20899, USA}

\date{\today}
\begin{abstract}
We report angle-dependent transport measurements investigating the metamagnetic transition in uranium ditelluride (\ce{UTe2}) at applied pressures just below the critical pressure $p_c$. Within the \textit{bc}-plane, the metamagnetic transition $H_m$ occurs below 15 T and serves as a sharp cutoff boundary for superconductivity near $p_c$. Tracking the angular evolution of $H_m$ indicates that the \textit{b}-axis field component remains the primary driver of metamagnetism in the immediate vicinity of $p_c$, adhering to $1/\cos\theta$ scaling. Furthermore, we observe a distinct spillover of superconductivity across the $H_m$ boundary, pointing to phase coexistence between the superconducting and field-polarized states. These findings demonstrate the interplay directional magnetic anisotropy and pressure-tuned electronic correlations in \ce{UTe2}.
\end{abstract}

\maketitle

\section{Introduction}

Heavy-fermion compounds host strongly correlated electron systems where the interplay between localized and itinerant degrees of freedom drives unconventional superconductivity beyond canonical Bardeen–Cooper–Schrieffer (BCS) theory\cite{stockert_magnetically_2011}. In some uranium-based materials, active \textit{5f} states make the electronic and magnetic properties highly sensitive to external conditions such as pressure and magnetic field\cite{ott_ube13_1983, fisher_specific_1989, butch_symmetry_2015, hayden_antiferromagnetic_1992}. Hybridization between the localized $f$ electrons near the conduction bands ultimately establishes the electronic structure and its tunability\cite{zwicknagl_dual_2003}. A premier example of this tunable behavior appears in uranium ditelluride (\ce{UTe2}), where complex electronic phases emerge under applied magnetic field and pressure\cite{noauthor_multicomponent_nodate}.

\begin{figure}
    \centering
    \includegraphics[width=1 \linewidth]{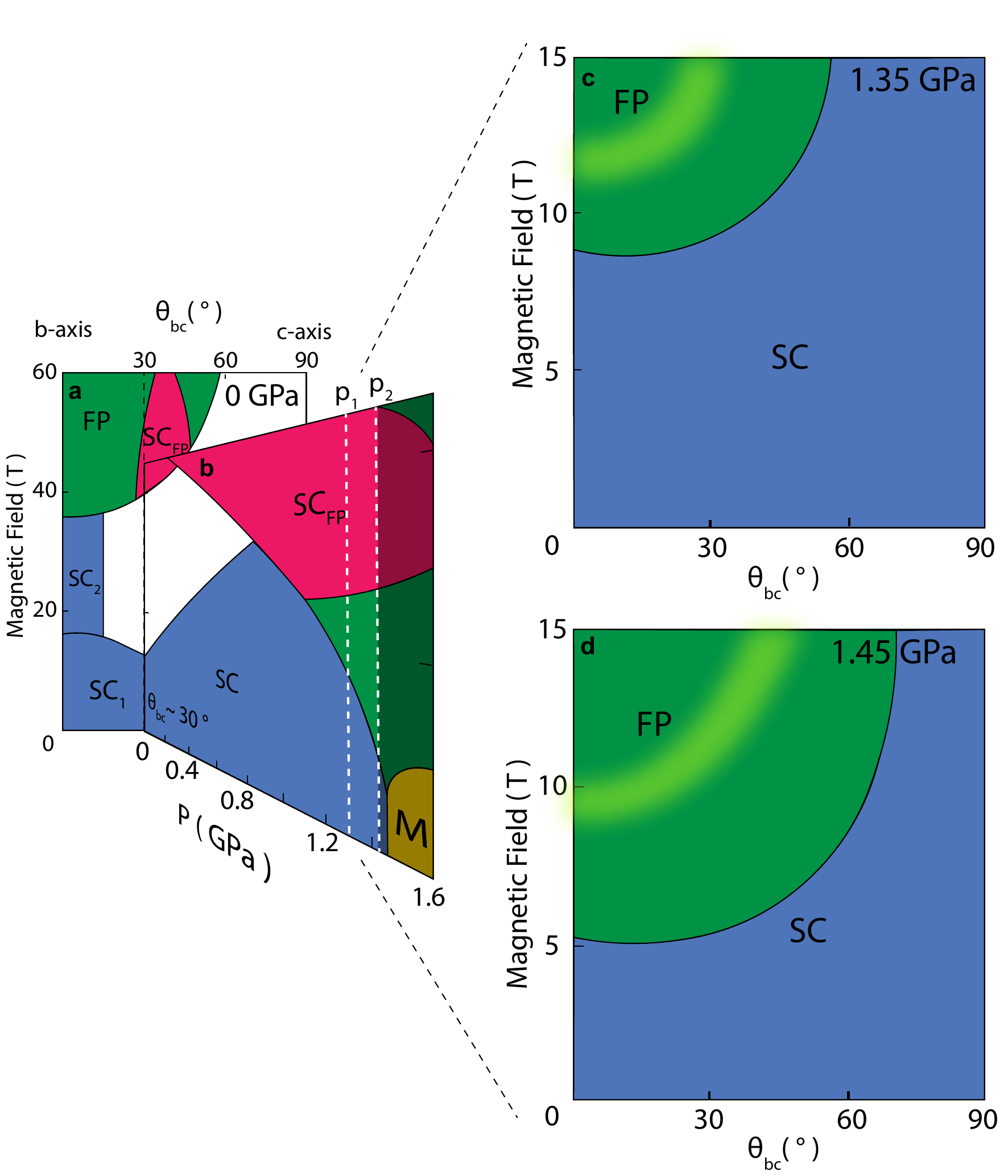}
    \caption{Schematic phase diagram of \ce{UTe2}, blue regions define the low-field superconductivity denoted by SC1 and SC2, green regions denotes the field-polarized phase, green stripe denotes the resistance maxima identified as $H_\text{peak}$, and pink regions denotes the high-field superconductivity SC3 or SC$_{FP}$. \textbf{a} At ambient pressure as a function of magnetic field and field orientation within the \textit{bc}-plane. \textbf{b} For field orientations between 25$\degree$ and 30$\degree$ in the \textit{bc}-plane as a function of pressure.\textbf{c-d} Phase diagram at  $p_c=1.35$ and \textbf{c} $p_c=1.45$ GPa as a function of magnetic field and angles within the \textit{bc}-plane at base temperature.}
    \label{fig:P}
\end{figure}

At ambient pressure, \ce{UTe2} exhibits a highly anisotropic field-dependent phase diagram featuring multiple superconducting phases and a pronounced metamagnetic transition, $H_m$ \cite{ran_nearly_2019, aoki_unconventional_2019}. The low-field superconductivity (SC1) phase is present in all crystallographic directions, with varying critical fields. A second low-field superconducting phase (SC2) emerges exclusively when the magnetic field is applied along the crystallographic \textit{b}-axis. This phase is interrupted by the metamagnetic transition occurring at a minimum field $H_m=35$ T, giving rise to the field polarized phase\cite{ran_extreme_2019, knafo_comparison_2021}. The sudden change in magnetization induced by the external magnetic field, delimited by the metamagnetic transition $H_m$, directly reflects substantial  modifications to the electronic structure of \ce{UTe2} \cite{helm_field-induced_2024, thebault_anisotropic_2022, rosuel_field-induced_2023}. Field rotation away from the \textit{b}-axis reveals a field-angle dependent curvature in the metamagnetic boundary, with contrasting profiles for rotations towards the \textit{a} and \textit{c} axes. Furthermore, a high-field superconducting phase (SC3 or SC$_\text{FP}$) exists exclusively within the field-polarized state for angles tilted away from the \textit{b}-axis (Fig.\ref{fig:P}(a)) \cite{lewin_field-angle_2024, miyake_metamagnetic_2019, knebel_field-reentrant_2019}.

Under hydrostatic pressure, a complex series of superconducting phases stabilize and persist up to a sample-dependent critical pressure $p_c \approx 1.55(0.15)$ GPa (Fig.\ref{fig:P}(b)) \cite{ran_enhancement_2020, braithwaite_multiple_2019, aoki_multiple_2020, thomas_evidence_2020}.  For pressures below 1 GPa, heat capacity \cite{vasina_connecting_2025} and pulsed-echo ultrasound \cite{kamat_thermodynamic_2026} measurements reveal a competition between the low-field superconducting states $\text{SC1}$ and $\text{SC2}$, where $\text{SC1}$ is systematically suppressed by $\text{SC2}$ with increasing pressure. At the same time, this pressure-induced mechanism drives the boundary of the field-polarized regime down to lower magnetic fields (Fig.\ref{fig:P}(b)) \cite{ran_expansion_2021, kamat_thermodynamic_2026}. For pressures above $p_c$, a magnetically ordered phase emerges suppressing superconductivity \cite{ran_expansion_2021, lin_tuning_2020,thomas_evidence_2020, braithwaite_multiple_2019, vasina_connecting_2025, ambika_possible_2022}. Inelastic neutron scattering measurements identify this competing ground state as an incommensurate antiferromagnet \cite{knafo_incommensurate_2025}. Additionally, nuclear magnetic resonance reveals coexisting ferromagnetic and antiferromagnetic correlations.\cite{ambika_possible_2022, vijayan_ambika_enhancement_2026}.

Any complete theoretical description of the electronic correlations in \ce{UTe2} must account for the highly direction-dependent phase boundaries in this material. Multiple rotation studies have attempted to define the extent and nature of the direction-dependent competition between SC$_{FP}$ and the field-polarized normal phase (FP) at ambient pressure. However, due to the difficulty in combining both pressure and angular resolution in one experiment, the evolution of the SC$_{FP}$ and FP boundary with pressure is poorly described by current literature. Understanding it may offer insight into the stability of spin-triplet superconductivity under pressure.


In this work, we present angle-dependent resistance measurements within the \textit{bc}-plane in the immediate vicinity of $p_c$.  The value of $H_m$ is substantially reduced compared to ambient pressure and we find that the field-angle dependence of $H_m$ in the \textit{bc}-plane changes significantly. These transport measurements reveal the field-angle phase diagram near $p_c$, demonstrating how highly directional electronic states dictate the stability of the field-polarized phase.

\section{Methods}
We synthesized single crystals of \ce{UTe2} using both chemical vapor transport (CVT) and molten salt flux (MSF) techniques. Superconducting samples grew via MSF in an equimolar ratio of NaCl and KCl with an initial composition of U:Te = 1:1.71, following the procedure by Sakai et al.\cite{sakai_single_2022}. Conversely, we prepared non-superconducting samples via CVT using a $950\degree \text{C}/850\degree\text{C}$ temperature gradient over one week with a starting ratio of U:Te = 1:2, as detailed by Frank et al.\cite{frank_orphan_2024}.

We measured four-contact electrical resistivity with current applied parallel to the \textit{a}-axis ($J \parallel a$). High-field experiments were performed at fields up to 15 T at the National High Magnetic Field Laboratory (NHMFL) and up to 14 T at the University of Maryland (UMD) on a Quantum Design Dynacool physical properties measurement system with the Electrical Transport Option. In both cases, pressure was applied via piston-cylinder apparatus. The pressure medium, Daphne 7575 oil, and sample were encapsulated in a Teflon cup. At NHMFL, we calibrated the room-temperature pressure with an accuracy better than 0.1 kbar by tracking the fluorescence R1 peak of a small ruby chip \cite{piermarini_calibration_1975}. The pressure cell was mounted to a single-axis rotator that pivoted the samples along the \textit{a}-axis, enabling continuous rotation within the \textit{bc}-plane. Immersing the entire assembly directly into a $^3\text{He}$ cryostat permitted transport measurements down to 400 mK.

The calibration of the piston-pressure cell at the University of Maryland was used tracking the superconducting transition temperature ($T_{c,\text{Pb}}$) of a high-purity lead piece enclosed with the sample. Measuring $T_{c,\text{Pb}}$ at ambient and applied pressures allowed us to calculate the cell pressure using the empirical relation $\Delta T_{c,\text{Pb}} / \Delta P = -0.364 \text{K/GPa}$ established by Bireckoven et al.\cite{bireckoven_diamond_1988}

A Hall sensor attached to the pressure cell determined the magnetic field orientation with respect to the samples. After subtracting the Hall resistance maximum and symmetrizing the magnetoresistance data, we identified the \textit{b}- and \textit{c}-axes by locating the minimum and maximum resistance positions, respectively. A step-by-step process of the data can be observed in the appendix Fig. \ref{fig:data}. A slight geometric misalignment indicates that the applied magnetic field was not perfectly perpendicular to the sample’s \textit{a}-axis. This deviation may arise from small changes in sample orientation during pressurization, as the sample can shift within the pressure cell regardless of its initial alignment.


\section{Results}
We measured the angular dependence of electrical resistance to map how the superconducting phase boundary evolves under hydrostatic pressure. These measurements track the direct transition from the zero-resistance superconducting state to the field-polarized phase across a sharp, first-order metamagnetic boundary at ambient pressure. To isolate effects unique to the superconducting state, we investigated both superconducting and non-superconducting samples under identical experimental conditions, directly contrasting their magnetotransport behavior within the \textit{bc}-plane.

Figures \ref{fig:P}(c,d) summarize the results of the field-angle phase diagrams obtained at 1.35 and 1.45 GPa, respectively. Superconductivity dominates across the entire \textit{bc}-plane for magnetic fields up to 15 T. The metamagnetic transition $H_m$, defined as the broad transition spanning from the onset of the resistance drop down to the zero-resistance state, determinate a distinct curved boundary that separates the low-field superconducting state from the field-polarized phase, primary located for angles close to \textit{b}-axis.  Increasing the pressure slightly from 1.35 to 1.45 GPa shifts the $H_m$ boundary to lower magnetic fields, making the anisotropic field-angle far more pronounced.

\begin{figure}[h]
    \centering
    \includegraphics[width=1\linewidth]{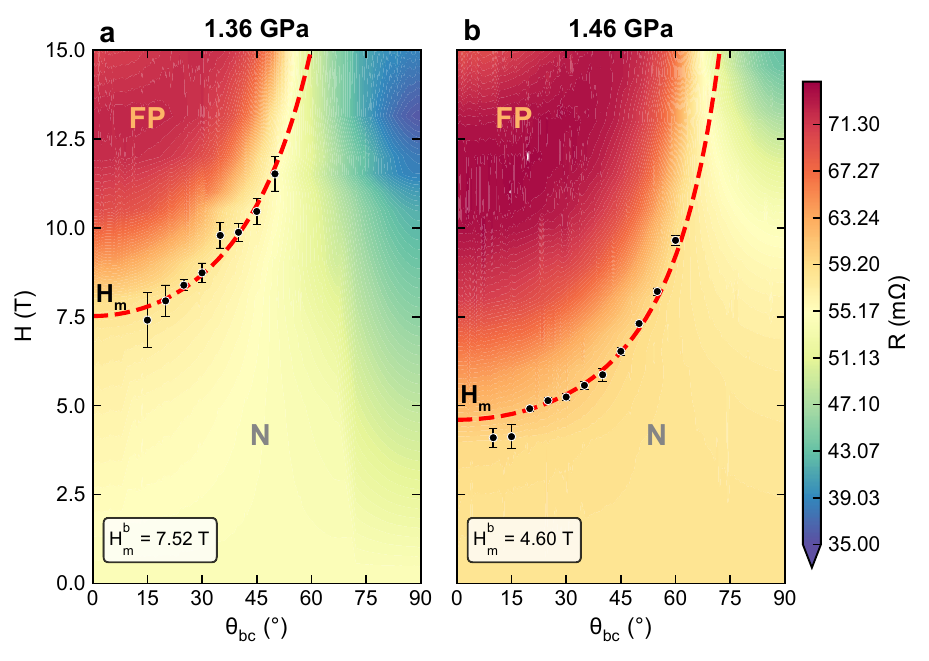}
    \caption{Field-angle resistance for non-superconducting sample within the \textit{bc}-plane diagram for \textbf{a} 1.35 GPa and \textbf{b} 1.45 GPa at 0.5 K and 0.4 K, respectively. Black dots represent the metamagnetic transition obtained from points of the magnetoresistance. Red line represents the fit obtained from $H_m^b/cos\theta$.}
    \label{fig:nsc_c}
\end{figure}

To isolate the metamagnetic behavior, non-superconducting reference sample was measured in the same pressure cell. Angle-dependent resistance measurements at 1.35 and 1.45 GPa define the metamagnetic boundary $H_m$ determined by the intersection of tangents drawn at the maximum transition slope and the low-field baseline, shown as black markers in Fig. \ref{fig:nsc_c}. This boundary delimits the field-polarized phase from the normal paramagnetic state. Within the field-polarized regime, a prominent magnetoresistance maximum emerges for fields exceeding 8 T when oriented near the \textit{b}-axis, whereas a low-resistance regime dominates for field orientations closer to the \textit{c}-axis.

\begin{figure*}
    \centering
    \includegraphics[width=1\linewidth]{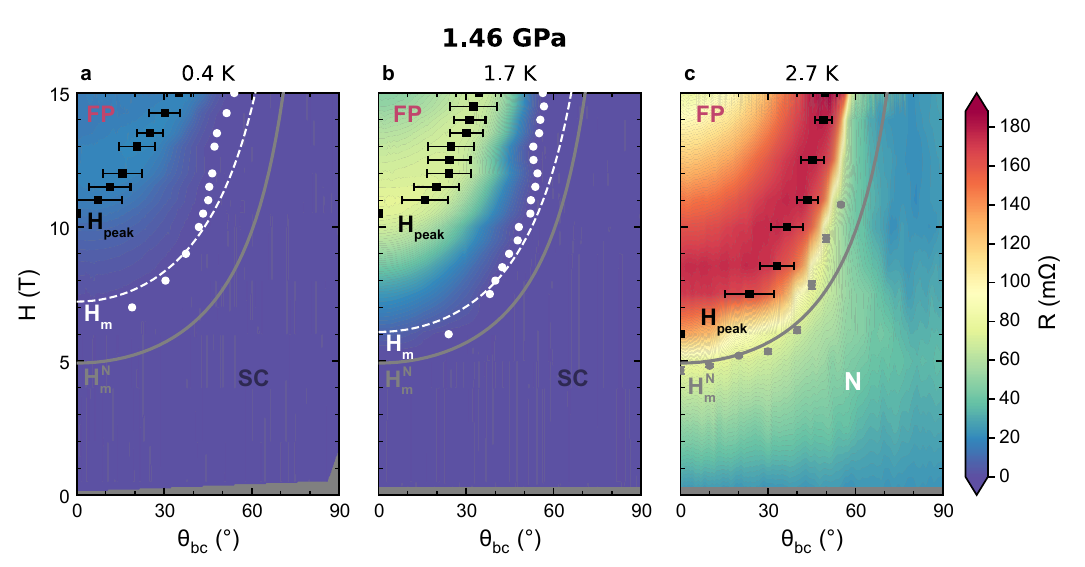}
    \caption{ Field-angle resistance for the superconducting sample within the \textit{bc}-plane measured at (\textbf{a}) 0.4 K, (\textbf{b}) 1.7 K, and (\textbf{c}) 2.7 K. Contour maps illustrate the angular and field evolution of the field-polarized phase. In all panels, white dots mark the zero-resistance, while black dots denote resistance maxima associated with $H_{\text{peak}}$. The grey line represents a $H_m^b/\cos\theta_{bc}$ fit to the 2.7 K data with $H_m^b=4.922(0.16)$, projected across all panels to highlight $H_m$ gradual shift toward lower fields with increasing temperature. White dashed lines serve as guides to the eye for $1/\cos\theta$ fits to $H_m$ values.}
    \label{fig:C}
\end{figure*}

Angle-dependent resistance measurements for superconducting samples across a range of temperatures track the field-angle evolution of these phases, as shown in Fig. \ref{fig:C}. Within the field-polarized regime, constant field angular sweeps reveal a pronounced resistance maximum, denoted as $H_\text{peak}$, that develops and sharpens with increasing magnetic field. The resistance maximum forms at fields slightly larger than the $H_m$ transition, which in this context is the characteristic field where superconductivity is suppressed. As temperature increases, the overall amplitude signal of the resistance increases, and $H_m$ overall curvature in the field-angle diagram remains comparable to other temperatures.

Figure \ref{fig:MR}(a-c) displays the angle-dependent transport measurements acquired at 1.45 GPa. These reveal a clear development of the resistance maxima, denoted as $H_\text{peak}$, for magnetic fields above 10 T, sharpens and becomes increasingly localized at higher field. With increasing magnetic field, $H_\text{peak}$ systematically shifts away from the \textit{b}-axis, persisting up to angles in the range of $\theta_{bc} \sim 30\degree - 60\degree$ before the superconducting phase takes over the transport response. At the same time, $H_m$ becomes steeper and more pronounced as we increase field. While these features persist with increasing temperature, $H_\text{peak}$ gradually broadens and loses definition. Notably, at base temperature, the magnetoresistance exhibits a prominent, plateau-like region prior to reaching $H_\text{peak}$.

Magnetoresistance curves reconstructed up to 15 T at different angles illustrate the angular shift of $H_m$ and $H_{c2}$, as shown in Fig. \ref{fig:MR}(d-f). Rotating the applied magnetic field away from the \textit{b}-axis towards the \textit{c}-axis systematically shifts $H_m$ to higher magnetic fields. The zero-resistance upper critical field yields $H_{c2}$ (1.45 GPa, 0.5 K) = 6.5 T along the \textit{b}-axis, consistent with previously reported values \cite{vasina_connecting_2025,lin_tuning_2020,knebel_anisotropy_2020}. 

Figure \ref{fig:tdep} tracks $H_\text{peak}$ as a function of temperature in the angle-dependent resistance measurements at a fixed field of 15 T for both the non-superconducting sample (Fig.\ref{fig:tdep}(a)) and the superconducting sample (Fig.\ref{fig:tdep}(b)). The non-superconducting sample presents an S-shape curvature, with a resistance maximum observed in the same angular range as its superconducting counterpart. As temperature increases, the overall amplitude of this feature decreases. In contrast, the superconducting sample displays an overall increase in resistivity with increasing temperature. Notably, as observed with increasing magnetic field, the $H_\text{peak}$ feature systematically shifts toward higher angles in the \textit{bc}-plane upon warming, exhibiting a sharp cutoff near $\theta_{bc} \sim 55\degree$. This temperature evolution of the phase boundary at 1.45 GPa strongly implies that the upper critical field $H_{c2}(0)$ would extrapolate to significantly higher fields if $H_m$ did not act as a cutoff boundary, as detailed in Fig.\ref{fig:Hc2} of the Appendix.

\section{Discussion}

At ambient pressure (Fig. \ref{fig:P}(a)), the metamagnetic transition at field $H_m$ bounds the field-polarized phase of superconducting \ce{UTe2} as a simple function of $\theta_{bc}$ and $\theta_a$ \cite{lewin_high-field_2025}. At low fields, the magnetic response is dominated by magnetocrystalline anisotropy arising from the dual character of \textit{5f} moments, establishing \textit{a} as the easy axis and \textit{b} as the hard axis \cite{miyake_metamagnetic_2019, knebel_field-reentrant_2019}. Above 34 T along the \textit{b}-axis, the field supplies sufficient energy to overcome the low-field anisotropy, prompting a dramatic jump in magnetization, giving rise to the metamagnetic transition, $H_m$ \cite{ran_extreme_2019}. This transition flips the magnetic anisotropy, making \textit{b} the easy axis and \textit{a} the hard axis \cite{miyake_metamagnetic_2019, knafo_comparison_2021}. Thermoelectric power and Hall effect anomalies suggest that $H_m$ coincides with a Fermi surface reconstruction \cite{niu_evidence_2020}, while an enhanced effective cyclotron mass and quasi-two-dimensional orbital polarization stabilize the field-polarized phase \cite{eaton_quasi-2d_2024}.This ambient electronic anisotropy dictates how $H_m$ evolves across different crystallographic planes. 

Magnetocrystalline anisotropy governs the field-angle dependence of $H_m$ at ambient pressure. Within the \textit{bc}-plane, $H_m$ follows a characteristic $1/\cos\theta$ dependence dictated solely by the field component along the \textit{b}-axis \cite{lewin_high-field_2025}. Whereas rotation within the $ba$-plane exhibits a steeper angular dependence, which can be described by adding $sin^2\theta+sin^4\theta$ terms, resulting in a non-trivial angular dependence around the \textit{b}-axis\cite{ran_extreme_2019, lewin_high-field_2025}. Hydrostatic pressure simply decreases the value of $H_m$ along the \textit{b}-axis, while the field-angle dependence of the transition remains largely unchanged. As the system approaches $p_c$, \textit{b} becomes the easy axis even at zero field, while the \textit{c}-axis evolves into the new hard axis \cite{li_magnetic_2021}. These pressure driven anisotropy shifts the stage for how the metamagnetic boundary and superconductivity evolve under applied fields near $p_c$. Crucially, this ambient-pressure field evolution serves as a guideline for high-pressure behavior, were \textit{b}-axis remains as the primary driver of metamagnetism. 

Near the critical pressure $p_c$, $H_m$ serves as an upper boundary for superconductivity across the entire \textit{bc}-plane, as presented in Fig. \ref{fig:P}(c,d). At 1.35 and 1.45 GPa, the field-angle phase diagrams clearly reveal two distinct regimes separated by $H_m$. At ambient pressure, the upper critical field significantly exceeds the conventional Pauli paramagnetic limit, consistent with a robust spin-triplet pairing state. Rather than undergoing standard orbital or paramagnetic pair breaking, superconductivity terminates abruptly at $H_m$, which serves as a strict cutoff boundary beyond which the field-polarized state takes over. This behavior appears to continue under applied pressure. To evaluate whether this abrupt cutoff is intrinsic to the underlying magnetic state, we compare these findings against the pressure response of the non-superconducting samples.

In non-superconducting samples near $p_c$, $H_m$ strictly retains its ambient $1/\cos\theta$ angular dependence, as presented in Fig. \ref{fig:nsc_c}. Determining $H_m$ from magnetoresistance via the intersection of tangents, drawn at the maximum transition slope and the low field baseline, demonstrates that the metamagnetic boundary mechanism remains intrinsic to the material and robust near critical pressure. This agreement confirms that the field component parallel to the \textit{b}-axis continues to drive the transition near $p_c$. 

\begin{figure*}
    \centering
    \includegraphics[width=0.7\linewidth]{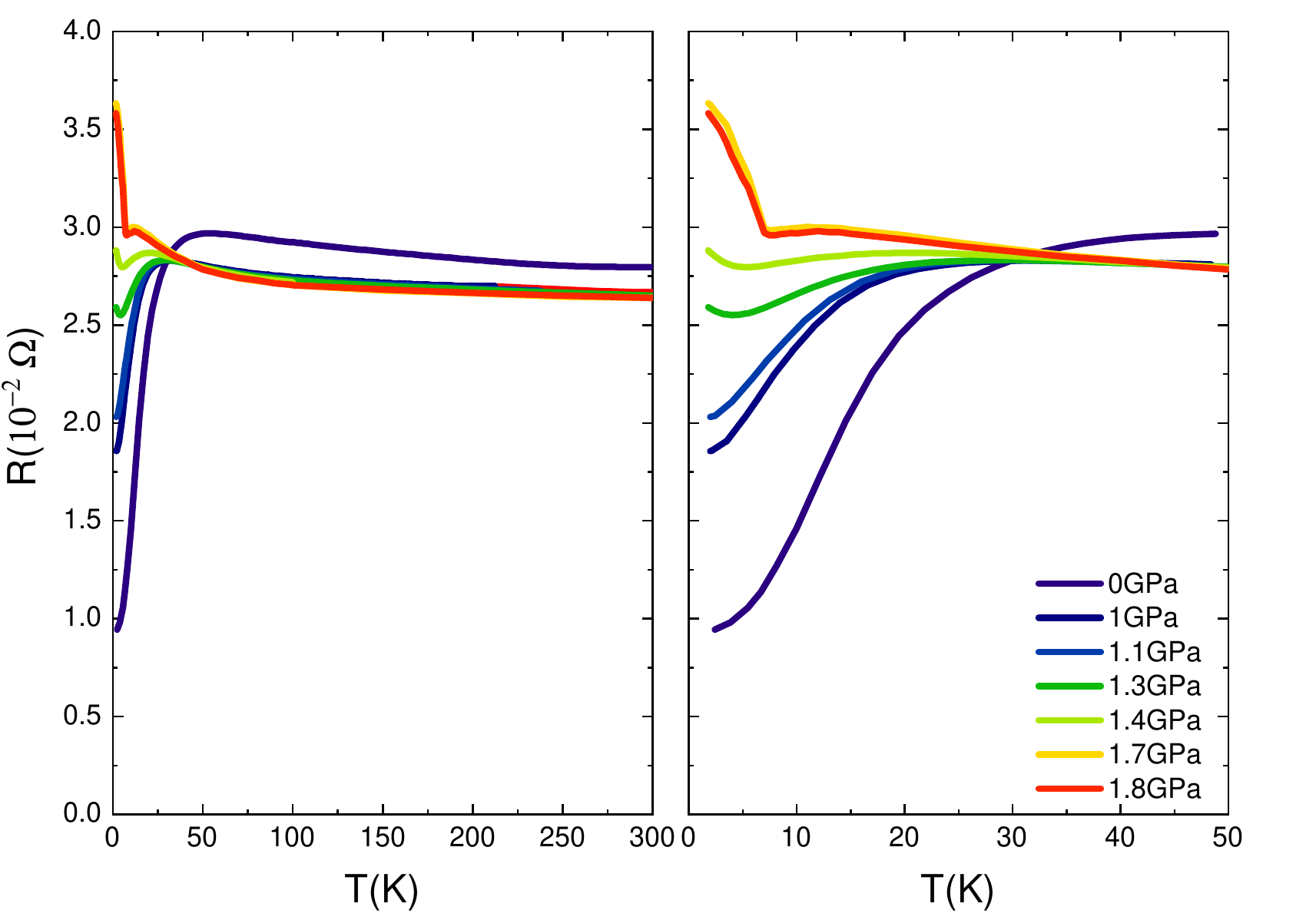}
    \caption{Resistance measurements for non-superconducting \ce{UTe2} as a function of temperature for pressure values of 0, 1, 1.1, 1.3, 1.4, 1.7, 1.8 GPa  }
    \label{fig:PNSC}
\end{figure*}

Large changes in the electrical resistance indicate that pressure systematically alters the electronic structure and local-moment hybridization in non-superconducting \ce{UTe2} (see Fig. \ref{fig:PNSC}, Appendix). At ambient pressure, the temperature dependent resistance exhibits a broad maximum around 50 K attributed to coherent Kondo lattice scattering. Applied pressure shifts this feature to lower temperatures, demonstrating strong coupling between pressure and hybridization. Above 1.4 GPa, mirroring the behavior observed in superconducting samples, the resistance curve changes dramatically, becoming less metallic and developing a low-temperature upturn below 6 K. This pressure induced tuning of the normal state directly influences how $H_m$ modifies the electronic structure across both sample types. 

\begin{figure}[h]
    \centering
    \includegraphics[width=1\linewidth]{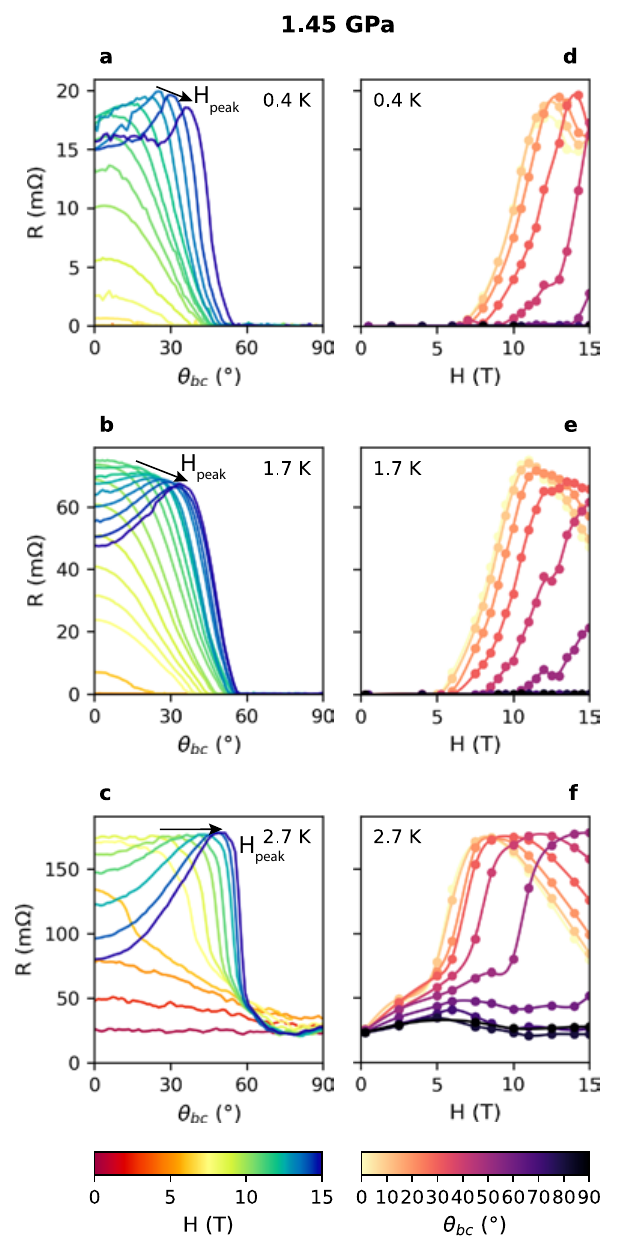}
    \caption{\textbf{a-c} Angle-dependent resistivity measurements at 1.45 GPa as a function of magnetic field up to 15 T for 0.4, 1.7, and 2.7 K. \textbf{d-f} Magnetoresistance curves constructed from angle-dependent measurements up to 15 T for different angles. Note the different vertical scales.}
    \label{fig:MR}
\end{figure}
Pressure systematically shifts $H_m$ to lower magnetic fields for all crystallographic directions, regardless of sample quality. In superconducting samples, $H_m$ functions as a sharp discontinuity rather than a conventional upper critical field boundary \cite{vasina_connecting_2025}. It restricts low field superconductivity at intermediate \textit{bc}-plane angles while fostering a high-field re-entrant superconductivity phase (SC3) \cite{ran_expansion_2021}. Fig. \ref{fig:C} illustrates how $H_m$ delineates the low-field superconducting state from the field-polarized regime up to 15 T. Within this field-polarized regime, magnetoresistance measurements reveal a distinctive resistance peak, $H_\text{peak}$, near the transition boundary.

The magnitude of the resistance at $H_\text{peak}$ decreases, at least at low temperature (Fig.\ref{fig:MR}(a–c)). Starting around 10 T, a feature at $H_\text{peak}$ emerges in the constant field angular measurement. With increasing field $H_\text{peak}$ shifts to higher fields as the field-angle rotates from the \textit{b}-axis toward the \textit{c}-axis, sharpening and narrowing as the magnetic field increases. Non-superconducting sample display an analogous feature, though the resistive peak remains noticeably broader (Fig.\ref{fig:MRNSC} (a-c) in the Appendix). In the superconducting sample upon warming, $H_\text{peak}$ gradually loses its definition and broadens significantly.

The broadening of $H_\text{peak}$ reflects domain nucleation and phase coexistence across the first-order metamagnetic phase transition, likely enhanced by pressure-induced inhomogeneity. For example, at fields exceeding $H_m$, because of the first order nature of the magnetic transition, localized superconducting pockets can persist inside the field polarized phase, generating spatial phase coexistence. Similar field-driven phase coexistence and electronic texture has been observed at first-order metamagnetic transitions in other correlated systems, such as \ce{Ca3Ru2O7}, where competing magnetic orders modulate on a microscopic scale \cite{sokolov_metamagnetic_2019}. Likewise, \ce{URu2Si2} exhibits spatial blending of the antiferromagnetic and hidden-order phases on the low-pressure side of the first-order phase transition \cite{amitsuka_pressuretemperature_2007}. However, while pressure sharpens the transition in \ce{URu2Si2} towards a bicritical point which two phases meet but do not coexist, applied pressure in \ce{UTe2} broadens the metamagnetic transition \cite{vasina_connecting_2025}, expanding the field range that stabilizes phase coexistence.

\begin{figure}[t]
    \centering
    \includegraphics[width=1\linewidth]{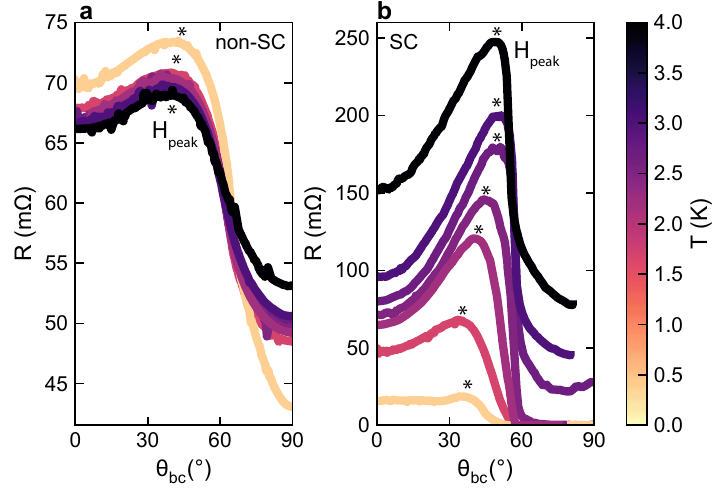}
    \caption{Angle-dependent resistance measurements as a function of temperature at fixed field 15 T of both \textbf{a} non-superconducting (non-SC) and \textbf{b} superconducting (SC) at 1.45 GPa.}
    \label{fig:tdep}
\end{figure}

Transport measurements show persistent field hysteresis across a wide field range, demonstrating that the first-order nature survives pressure-induced transition broadening \cite{ran_expansion_2021, lin_tuning_2020, knebel_c-axis_2024}. Fig. \ref{fig:tdep} shows further evidence for a comparison of the resistance at 15 T in the field-polarized phase, between the superconducting and non-superconducting samples. In non-superconducting \ce{UTe2}, scattering from phonons and other thermal excitations broadens and decreases the magnitude of the 15 T magnetoresistance as temperature increases, following conventional metals \cite{pippard_magnetoresistance_1989}. Conversely, superconducting \ce{UTe2} exhibits an anomalous monotonic resistance increase with temperature to temperatures well above $T_c$. 

This behavior is particularly striking when comparing Figures \ref{fig:nsc_c}(b) and \ref{fig:C}, making note of the resistance values. In the field-polarized phase of the superconducting sample, the resistance in the normal state increases by almost an order of magnitude upon heating from 0.4 K to 4 K. The $H_m$ phase boundary, as defined by the edge of zero resistance, is pushed to higher field at low temperature. A possible explanation for this effect is the presence of heterogeneous superconducting pockets in the field-polarized phase. Surprisingly, the range of stability of these pockets would seem to extend to twice the value of $H_m$ at higher temperature, which matches $H_m$ of the non-superconducting sample. 

An alternative possible cause of the very low resistance of the field-polarized phase might be a dramatic reduction in the scattering of electrons from magnetic fluctuations in this field range, but this explanation seems inconsistent with the fact that the angular dependence of the metamagnetic phase boundary is the same in superconducting and non-superconducting samples. Furthermore, both samples share fundamental magnetic anisotropy, maintaining higher resistance along the \textit{b}-axis than along the \textit{c}-axis even above $T_c$. To understand how these anisotropic interactions constrain the superconducting boundary, we evaluate standard models against our data. 

Although $H_{c2}$ and $H_m$ form separate phase boundaries at ambient pressure, they merge near $p_c$ into a single boundary.
At ambient pressure, orbital pair breaking limits $H_{c2}$ in the SC1 phase, whereas $H_m$ bounds the SC2 and SC3 phases. Near $p_c$, evaluating both mechanism independently isolates the true physical driver of this boundary. Standard orbital pair-breaking serves as a model for anisotropic spin-triplet superconductivity via the effective mass relation:

\begin{equation}
    H_{c2} = \left( \left(\frac{\sin\theta \cos\phi}{H_{c2a}}\right)^2 + \left(\frac{\sin\theta \sin\phi}{H_{c2c}}\right)^2 + \left(\frac{\cos\theta}{H_{c2b}}\right)^2 \right)^{-1/2}
    \label{eq:orbital}
\end{equation}
where $\theta$ and $\phi$ define the field orientation relative to the \textit{b} and \textit{a} axes, respectively. $H_{c2}^a$, $H_{c2}^b$, $H_{c2}^c$ are the upper critical field values for the crystallographic axis a, b and c, respectively \cite{lewin_field-angle_2024}. For our setup ($\phi = 90 \degree$), $H_{c2}^c$ exceeds our maximum field range of 15 T, the effective mass model will converge to a $1/\cos\theta$ angular scaling within the measured regime. Suggesting that orbital pair limiting does not shape the superconducting phase boundary near $p_c$, instead $H_m$ acts as the dominant cutoff \cite{lin_tuning_2020, knebel_anisotropy_2020}.

In contrast to orbital models, $H_m$ has been described by angular scaling models. At ambient pressure, the field-polarized phase boundary obeys the scaling relation:

\begin{equation}
    H_m = \frac{H_m^b}{\cos\theta_{bc}} + \alpha_2\sin^2\theta_a + \alpha_4\sin^4\theta_a
    \label{eq:sylvia}
\end{equation}
where $H_m^b$ is the \textit{b}-axis metamagnetic field, $\theta_{bc}$ and $\theta_a$ denote the field angles relative to the \textit{b} and \textit{a} axes and $\alpha_2$ and $\alpha_4$ are scaling parameters \cite{lewin_high-field_2025}. Non-superconducting samples near $p_c$ follow this $1/\cos\theta$ scaling behavior within the \textit{bc}-plane, confirming that the transition is driven entirely by the magnitude of the field component parallel to the \textit{b}-axis. Analogous to single component angular dependencies of field-driven phase boundaries are observed in related systems such as \ce{UCoGe} \cite{bay_angular_2014}. In superconducting \ce{UTe2}, deviations from $1/\cos\theta$ scaling emerge at high angles. Nevertheless, both superconducting and non-superconducting samples demonstrate that the metamagnetic transition serves as the primary driver mechanism governing the phase boundary.

\begin{figure*}
    \centering
    \includegraphics[width=0.8\linewidth]{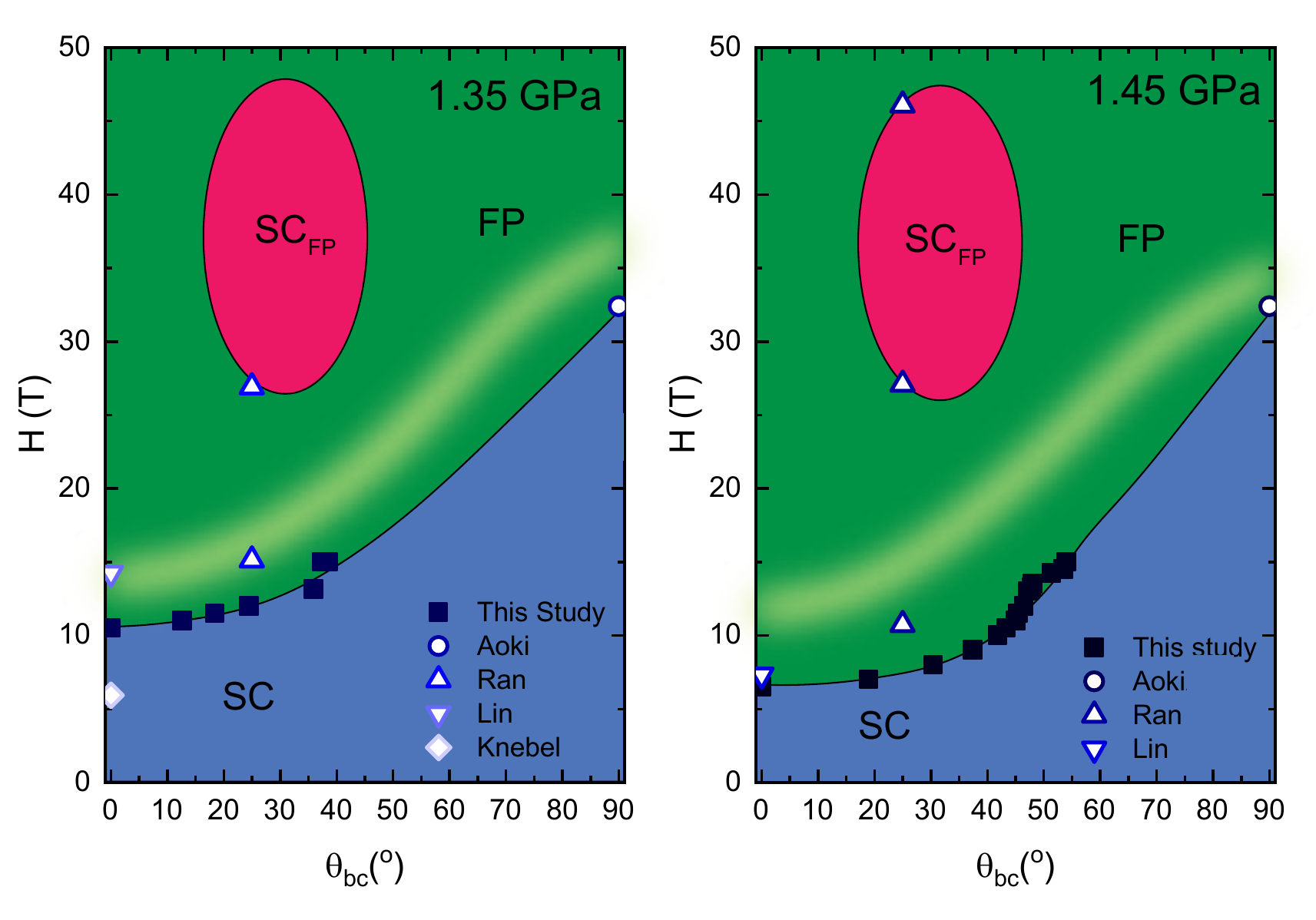}
    \caption{Phase diagram at base temperature constructed from resistance data and complemented with literature data. For resistance measurements, delimited by the black squares, the zero resistance was selected to extract the points. Open data points corresponds to literature. Open circles Aoki et al. \cite{aoki_field-induced_2021}, up triangles Ran et al. \cite{ran_expansion_2021}, down triangles Lin et at. \cite{lin_tuning_2020}, diamond Knebel et al. \cite{knebel_anisotropy_2020}. }
    \label{fig:prop_data}
\end{figure*}

Integrating our results with previously reported phase boundaries from Ran et al.\cite{ran_expansion_2021}, Lin et al.\cite{lin_tuning_2020}, Aoki et al.\cite{aoki_field-induced_2021}, Knebel et al.\cite{knebel_anisotropy_2020}, Fig. \ref{fig:prop_data} reveals how $H_m$ evolves relative to the field-polarized superconducting phase (SC$_{FP}$ or SC3). Because $H_m$ remains well separated from SC3 near $p_c$ \cite{ran_expansion_2021}, studying the field-polarized regime in the vicinity of SC3 could provide key insights into the mechanisms stabilizing high field re-entrant superconductivity. Moreover, recent observations of superconducting spillover across $H_m$ suggest that entering the field-polarized state might not require a large energetic barrier \cite{ran_expansion_2021,wu_direct_2026, wu_quantum_2025}.

Comparing the pressure evolution of the metamagnetic transition in \ce{UTe2} with other uranium-based \textit{5f}-electron systems highlights its unconventional nature. For instance, paramagnetic \ce{UCoAl} represents a classic example of itinerant-electron metamagnetism, where hydrostatic pressure shifts the metamagnetic transition to higher values. This behavior is well-described by a standard Landau expansion of the free energy, despite the system not strictly satisfying the Stoner criterion\cite{goto_metamagnetism_2000}. On the other hand, antiferromagnetic $\text{UNiAl}$ displays a decreasing critical field of the metamagnetic transition under pressure as the transition tunes toward second-order behavior. Specifically, this field-induced metamagnetic transition drives the system directly from an antiferromagnetic state into a highly polarized, forced ferromagnetic phase \cite{prokes_magnetic_1999}. Such pressure-induced shifts of the metamagnetic field are common features in \textit{5f} systems, as seen in the displacement of the magnetoresistance maximum in \ce{UPt3}\cite{bakker_metamagnetic_1992} and the scaling of the critical field in the itinerant ferromagnet \ce{U3P4}\cite{araki_metamagnetic_2014}. 

Heavy fermion superconductor \ce{UTe2}, however, does not fit neatly into either the itinerant metamagnetic framework exemplified by \ce{UCoAl} or the field-induced magnetic transitions observed in magnetically ordered systems such as \ce{UNiAl}. Given its strong magnetic anisotropy and pronounced electronic correlations, the metamagnetic transition in \ce{UTe2} is driven by an intricate interplay of competing magnetic fluctuations, hybridization effects, and a potential Fermi-surface reconstruction. Consequently, the pressure evolution of $H_m$ reflects a highly unconventional profile of \textit{5f}-electron interactions that escapes simple itinerant descriptions, highlighting the uniquely correlated nature of the \textit{5f} ground state in \ce{UTe2}. Ultimately, further experimental investigations, such as inelastic neutron scattering to probe the underlying spin dynamics near $p_c$, alongside advanced theoretical studies will be essential to fully elucidate these intricate and competing phenomena.


\section{Conclusion}
In conclusion, we have conducted a comprehensive study of the angle-dependent resistivity of \ce{UTe2} within the \textit{bc}-plane under hydrostatic pressures of 1.35 and 1.45 GPa in magnetic fields up to 15 T. The resulting field-angle phase diagrams demonstrate that the metamagnetic transition $H_m$ serves as a sharp cutoff boundary for superconductivity near $p_c$. $H_m$ retains the $1/\cos\theta$ angular scaling, confirming that the projection of the magnetic field along the hard \textit{b}-axis remains the primary driver of metamagnetism under pressure.

Furthermore, the broadening of the angular resistance anomaly $H_\text{peak}$ alongside transport hysteresis highlights a pressure-induced stabilization of phase coexistence between localized superconducting regions and the field-polarized state across a robust first-order transition. These findings reveal that applied pressure fundamentally reorganizes the Fermi surface and Kondo lattice in \ce{UTe2}, underscoring the central role of directional magnetic anisotropy and strong electronic correlations in shaping its exotic pressure phase diagram.

\section{Acknowledgments}
This work was supported by the National Science Foundation (NSF) Division of Materials Research Award No. DMR-2514293, Department of Energy, Office of Basic Energy Sciences Award No. DE-SC-0019154 (sample preparation) and the Maryland Quantum Materials Center.
The National High Magnetic Field Laboratory was supported by the National Science Foundation through NSF/DMR-2128556 and the State of Florida.
NPB, CEF and SKL were supported by NIST.
Identification of commercial equipment does not imply recommendation or endorsement by NIST.

\bibliography{citations}

\section{Appendix A: Electrical Resistance Measurements}

\begin{figure*}
\centering
    \includegraphics[width=1\linewidth]{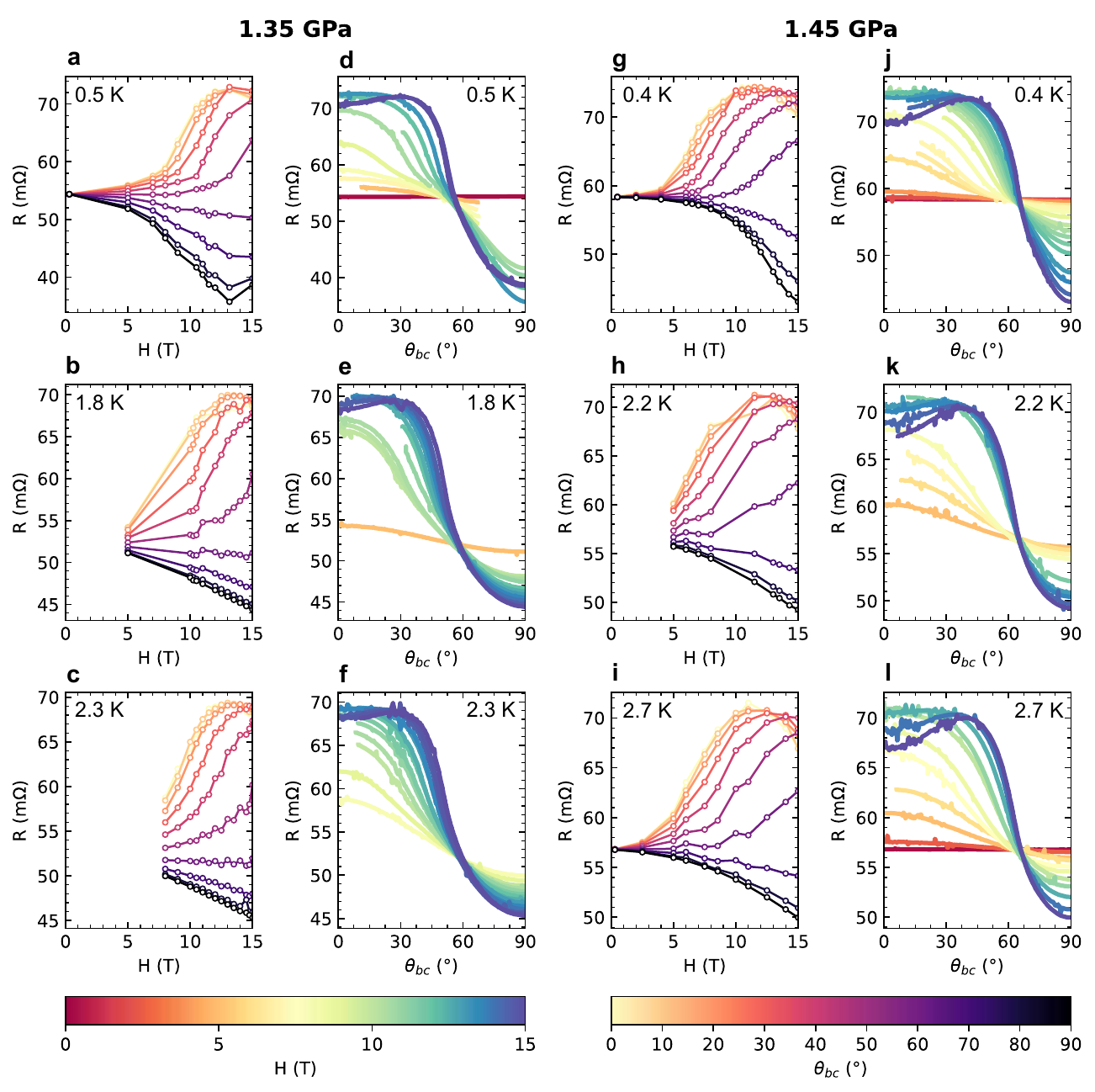}
    \caption{Measurements from non-superconducting sample at 1.35 GPa and 1.45 GPa. \textbf{a-c, g-i} Angle-dependent resistivity measurements.\textbf{d-f, j-l} Magnetoresistance curves extracted from angle-dependent measurements at different angles.}
    \label{fig:MRNSC}
\end{figure*}

\begin{figure}
    \centering
    \includegraphics[width=1\linewidth]{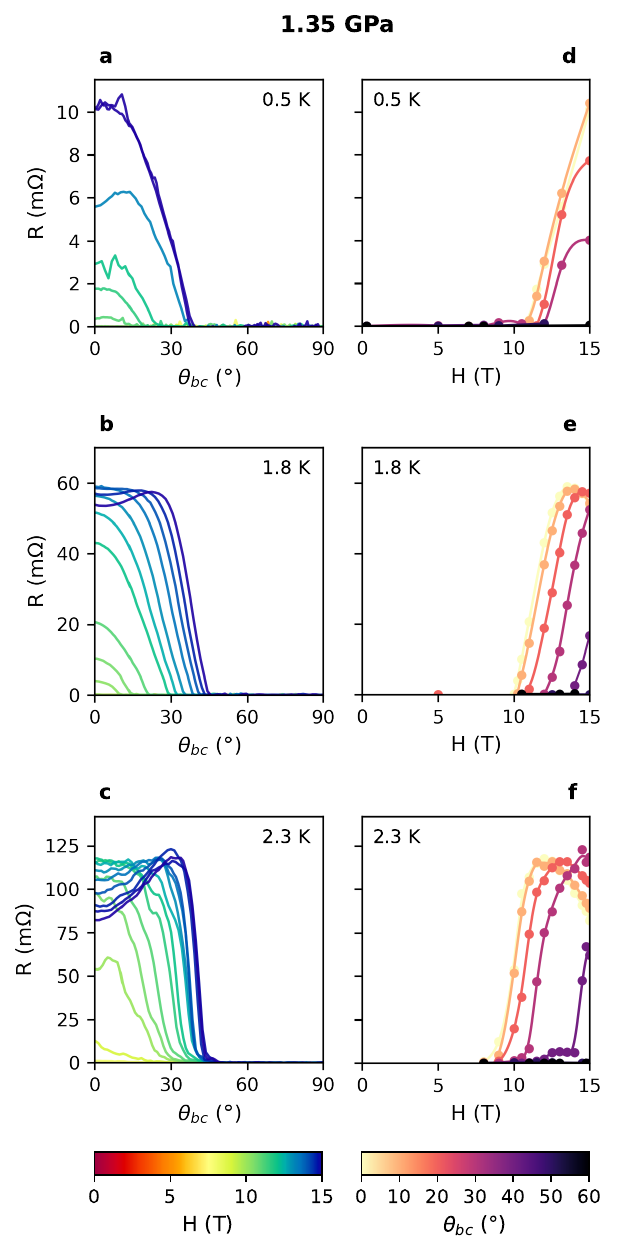}
    \caption{\textbf{a-c} Angle-dependent resistivity measurements at 1.35 GPa as a function of magnetic field up to 15 T for 0.5, 1.8, and 2.3 K. \textbf{d-f} Magnetoresistance curves extracted from angle-dependent measurements up to 15 T for different angles. }
    \label{fig:MR2}
\end{figure}

Non-superconducting single crystal grown via CVT and superconducting single crystal grown via MSF were prepared for four-point electrical resistance measurements with current applied parallel to the \textit{a}-axis ($J \parallel a$). Crystal orientations were verified using Laue back-scattering X-ray diffraction. Figures \ref{fig:MRNSC}, \ref{fig:MR}, and \ref{fig:MR2} present the complete set of angle-dependent transport data collected within the \textit{bc}-plane for both samples.

\section{Appendix B: Determination of $H_m$ and $H_\text{peak}$}

\begin{figure*}
    \centering
    \includegraphics[width=1\linewidth]{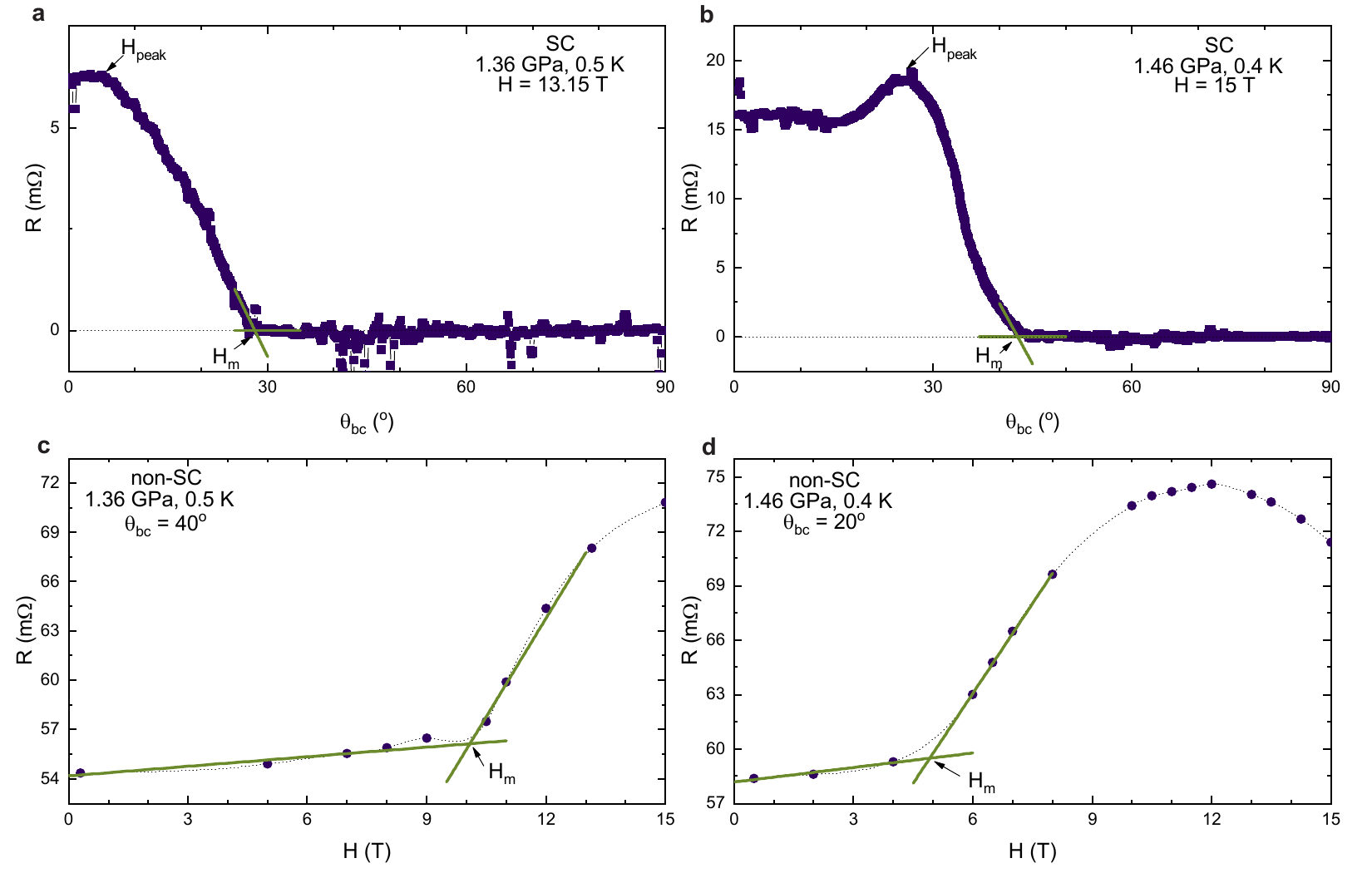}
    \caption{Selected resistance measurements to show the criteria used to extrapolate $H_m$ and $H_\text{peak}$ for \textbf{a,b} superconducting and \textbf{c,d} non-superconducting samples.}
    \label{fig:def}
\end{figure*}

To consistently extract the metamagnetic transition field ($H_m$) and the resistance peak field ($H_\text{peak}$) across all field orientations in Figs. \ref{fig:nsc_c} and \ref{fig:C}, the following criteria were applied.
For superconducting sample (Fig.\ref{fig:def}(a,b)), $H_m$ was defined as the angle at which the tangent line at the maximum slope of the transition extrapolates to zero resistance. $H_\text{peak}$ was identified as the angle corresponding to the maximum in resistance.
For non-superconducting samples (Fig.\ref{fig:def}(c,d)), $H_m$ was defined with the magnetoresistance at the field at which the tangent line at the maxima slope of the transition connects with the tangent line at low fields. 



\section{Appendix C: Truncation of Superconductivity}

\begin{figure*}
    \centering
    \includegraphics[width=0.7\linewidth]{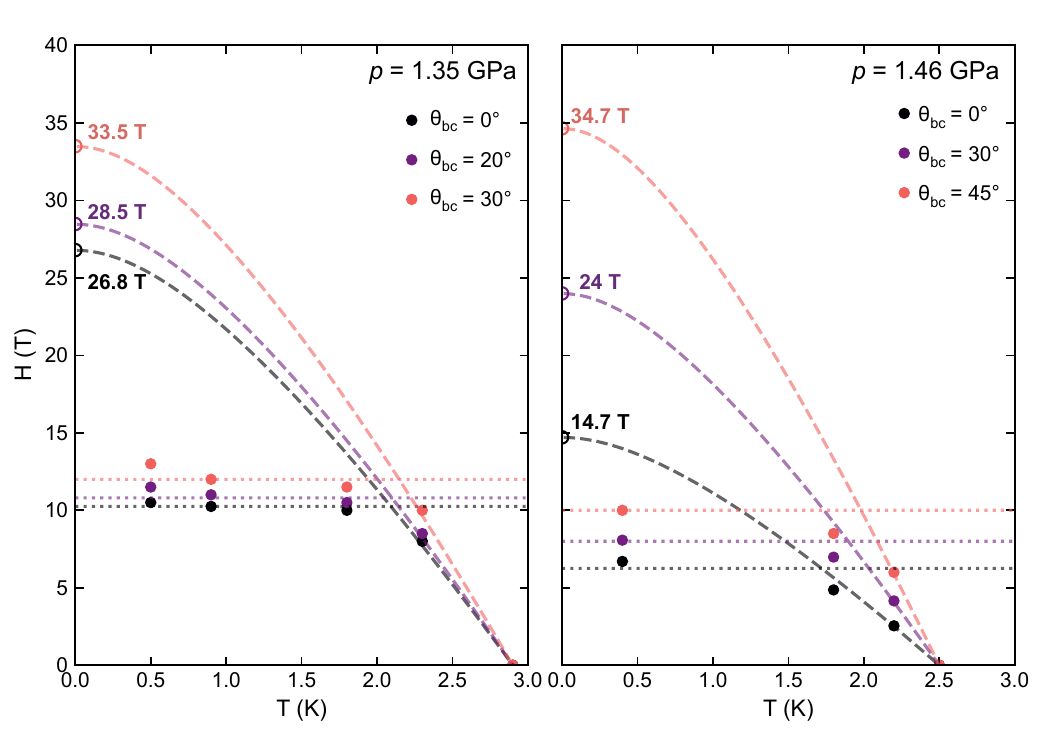}
    \caption{Open labels indicate the expected upper critical fields calculated using the Werthamer–Helfand–Hohenberg equation, $H_{c2}(0)=-0.693\times T_c \times \frac{dH_{c2}}{dT}\bigg|_{T_c}$, where is estimated by considering the two closest data points to $T_c$. Dashed curves lines serve as guides to the eye. }
    \label{fig:Hc2}
\end{figure*}

Figure \ref{fig:Hc2} provides an overview of the superconducting phase boundary along with marked upper critical fields ($H_{c2}$). This comparison demonstrates an explicit truncation of the superconducting phase by the field-polarized regime as the magnetic field tilts in angle. Straight dashed lines serve as guides to the eye indicating the projected trajectory of $H_{c2}$ prior to truncation.

\section{Appendix D: Pressure Measurements on Non-Superconducting Samples}
Angle-dependent resistance measurements were performed using the 18 T General Purpose Superconducting Magnet at the National High Magnetic Field Laboratory (NHMFL). Four-probe resistance measurements were conducted on both superconducting and non-superconducting samples mounted in a piston-cylinder pressure cell.

To monitor the angular position of the pressure cell during rotation, a Hall sensor was attached to its exterior. The sensor response depends on its orientation relative to an applied magnetic field. When a small magnetic field is applied perpendicular to the sensor, a maximum response is observed, whereas no response is expected when the sensor is parallel to the field. By tracking this periodic response, we can determine the motor step position corresponding to the sensor's maximum response and establish the relationship between motor steps and angular displacement.

Since the samples were mounted such that rotation occurred within the bc-plane, additional corrections were required to determine the direction of rotation, either from the b-axis toward the c-axis or vice versa. Based on previous experiments the resistance maximum is associated with the b-axis. Magnetoresistance measurements were extracted from the angle-dependent resistance data by selecting a fixed angular position for each magnetic field and temperature.

\begin{figure*}
    \centering
    \includegraphics[width=1\linewidth]{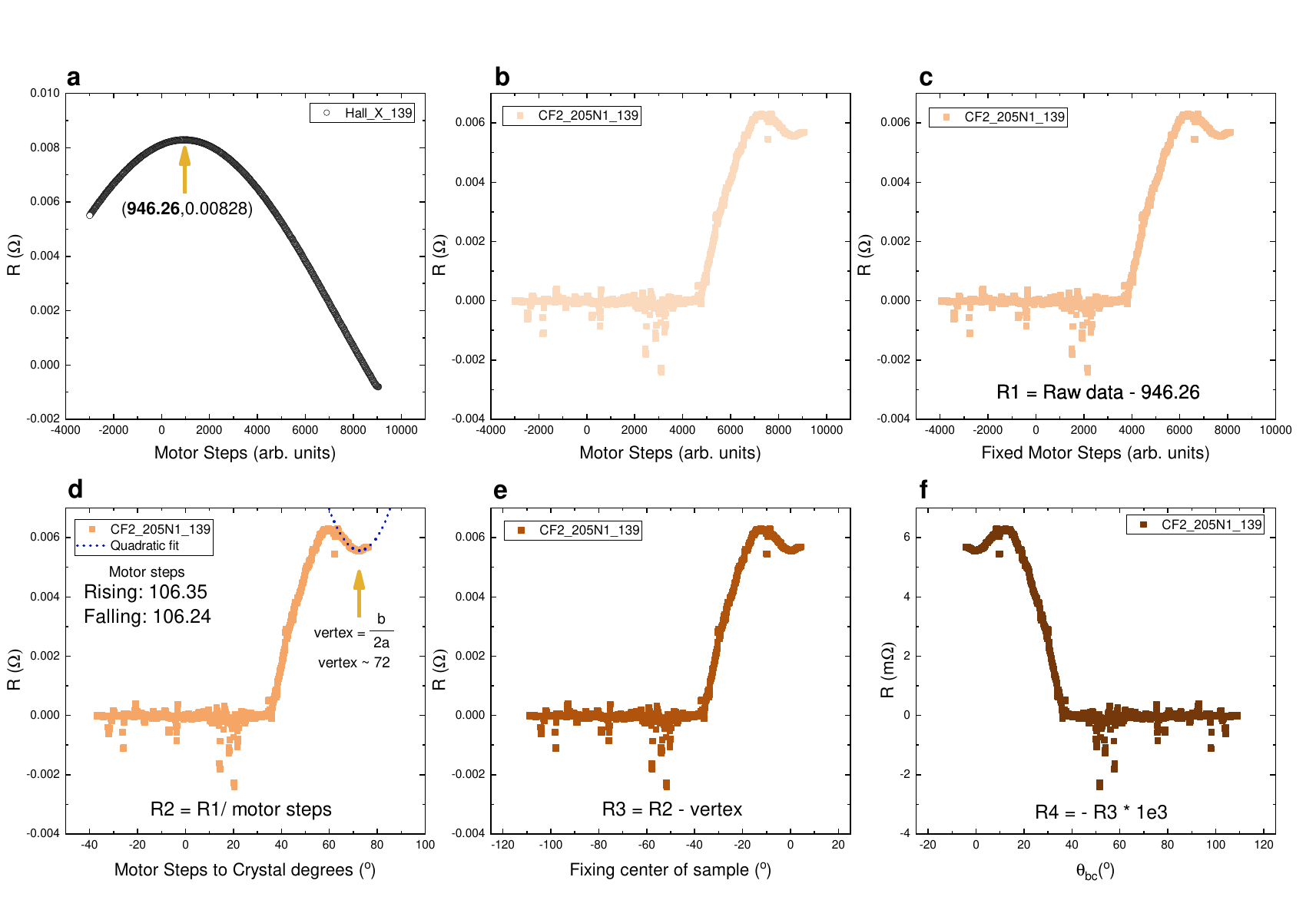}
    \caption{Step by step guide on the data analysis with a full description in appendix D.}
    \label{fig:data}
\end{figure*}

Figure \ref{fig:data} illustrates the step-by-step procedure used to process the raw data and determine the angular orientation of the sample within the bc-plane:
\begin{itemize}
    \item[(a)] Hall sensor resistance as a function of motor steps. The data were fitted using a sine function to determine the position of the resistance maximum and its corresponding motor step value.
    
    \item[(b)] Raw resistance data obtained from the superconducting sample as a function of motor steps.
    
    \item[(c)] The motor step position corresponding to the maximum Hall sensor response was subtracted from the raw motor step values from the sample to establish a common angular reference from the pressure cell.
    
    \item[(d)] Each single axis rotator requires an individual calibration to convert motor steps into angular displacement. Additionally, mechanical backlash causes the step calibration to depend on the direction of rotation. Therefore, separate calibration factors were used depending on whether the motor was moving in the increasing (rising) or decreasing (falling) direction. For this particular rotator, the calibration factors were 106.35 steps/degree for rising motion and 106.24 steps/degree for falling motion. Applying the corresponding calibration factor converts the motor step values into sample angular displacement. 
    
    The result sample angular coordinates can be corrected to account for the crystal symmetry. In this case, a quadratic function was fitted to the resistance data in a region where superconductivity did not dominate the angular dependence. The vertex of the quadratic fit was used to determine the symmetry point of the crystal.

    Because the experimental setup was constrained by the sample environment and the length of the electrical wires connected to the pressure cell, a complete rotation was not possible. Rotating beyond the accessible angular range could damage or break the electrical connections. 
    
    \item[(e)] Once the crystal coordinates and symmetry point were determined, the angular data were shifted accordingly to center the measurements with respect to the b-axis. This procedure is particularly important because the superconducting response becomes dominant near the c-axis, making the direct identification of the symmetry point from the resistance maximum less reliable.

    \item[(f)] Finally, we redefine the angle such that the b-axis is at 0$\degree$ and the c-axis at 90$\degree$.
    
\end{itemize}

Note that the relative error in the resistance measurement becomes large when the measured resistance approaches zero once the sample is superconducting. Due to the very long wiring to the sample in the sample environment, the Lake Shore Model 372 AC resistance bridge is sensitive to additional effects in the measurement circuit, such as parasitic inductance and ground loops, despite best efforts to minimize them.

\end{document}